\documentclass[a4paper,11pt]{article}
\usepackage{pos}

\title{Kaon physics at a next-generation XFEL facility}

\author*[a]{Cristina Lazzeroni}
\author[b]{Karim Massri}
\author[a]{Ceyhan Sam}
\author[a]{Jack Sanders}

\affiliation[a]{School of Physics and Astronomy, University of Birmingham,\\
 Edgbaston, Birmingham B15 2TT, United Kingdom}

\affiliation[b]{Physics Department, Lancaster University,\\
Lancaster LA1 4YB, United Kingdom}

\emailAdd{cristina.lazzeroni@cern.ch}
\emailAdd{karim.massri@cern.ch}

\abstract{High intensity, ultrashort pulses of X-rays create a range of new possibilities in physics and applications across the sciences.
While the first X-ray free electron laser (XFEL) became operational in 2009, next-generation XFELs offer unique beam properties, for instance ultrashort pulses and ultra-high brightness.
A concept for a non-invasive, synergistic, and relatively compact kaon experiment at a next-generation XFEL facility is presented in this paper, potentially offering a groundbreaking new opportunity in particle physics.}

\FullConference{13th International Conference on Kaon Physics (KAON2025)\\
8-12, September, 2025\\
Mainz, Germany\\}

\begin{document}
\maketitle

\section{Introduction}
Rare and ultra-rare particle decays are the ideal environment for accessing very high-mass scales and identifying indirectly the presence of New Physics. 
Ideally suited processes are both highly suppressed and precisely predictable within the SM, while being exceptionally sensitive to physics beyond the SM. 
The ultra-rare decay of a kaon (charged and neutral) to a pion and two neutrinos plays a very special role and is called the ``golden-plated'' mode, being largely
unaffected by long-distance dynamics and therefore enabling the SM prediction to achieve remarkable theoretical precision. These transitions are sensitive to 
many well motivated BSM scenarios that are fully consistent with present high-energy data and would still give rise to large deviations from the SM in the golden-plated modes~\cite{theo}.
In particular, ultra-rare decays $K_L \rightarrow \pi^0 \nu \bar{\nu}$ are the theoretically most pristine channel to search for physics beyond the SM. 
The SM prediction of its branching ratio is  $2.87(7)(2)(23) [2.78(6)(2)(29)] \times 10^{-11}$~\cite{kaonworkshop} based on UTfit~\cite{utfit}  [CKMfitter ]~\cite{ckmfit} input, where the uncertainties are from short-distance, 
long-distance and parametric effects, respectively. The dominant uncertainties, currently at the level of 10\%, are parametric in nature and mainly due to the uncertainty in 
the determination of the CKM parameters~\cite{theo1}. A precise measurement of this decay also constrains the CKM unitarity triangle from kaon observables alone~\cite{theo2}, yielding a precision test 
of the SM that is complementary to the beauty physics programme.

Kaon decay experiments are, in many ways, the quintessential intensity-frontier experiments because of the relatively small number of kaon decay modes and the relatively 
simple final states, combined with the relative ease of producing intense kaon beams. Detection of the golden-plated kaon decays is however very challenging experimentally, 
due to the presence of two practically undetectable neutrinos and of background sources in excess of several orders of magnitude.
Kaon experiments generally requires a dedicated setup, since the typical size and environment prevent multi-purpose collider experiments to select statistically significant clean 
samples of these processes. The neutral kaon decay $K_L \rightarrow \pi^0 \nu \bar{\nu}$ presents an even greater challenge than the charged kaon one, since neither 
the initial kaon nor the decay products carry electrical charge, preventing direct tracking or momentum measurement.

The NA62 experiment at CERN uses a decay-in-flight technique~\cite{na62} to study the $K^+ \rightarrow \pi^+ \nu \bar{\nu}$ decay. 
After reporting evidence of the charged kaon decay from data collected between 2016 and 2018~\cite{na62_1}
NA62 has recently obtained the first $5\sigma$ observation of this decay by analysis of the data taken up until 2022~\cite{na62_2}, and aims to accumulate 3 times more data by end 2026.

Discriminating $K_L \rightarrow \pi^0 \nu \bar{\nu}$ from abundant backgrounds from other decays relies heavily on vetoing the presence of additional final-state particles. 
The most stringent direct experimental constraints on the neutral kaon decay currently come from the KOTO experiment at JPARC, that utilises a narrow neutral beam (``pencil'' beam)
that allows for transverse momentum reconstruction. The current KOTO upper limit is $2.2 \times 10^{-9}$ (90\% CL), with a single-event sensitivity of $9.33 \times 10^{-10}$~\cite{koto_1}.
The next-generation experiment KOTO II is planned: still relying on the same experimental technique, KOTO II will enable the first observation of the 
$K_L \rightarrow \pi^0 \nu \bar{\nu}$ decay, improving the sensitivity by over two orders of magnitude and reaching the $O(10^{-12})$ level~\cite{koto_2}.
All current and upgraded experiments - NA62, KOTO and KOTO-II - rely on a flat-top beam structure.

X-ray free electron laser (XFEL)~\cite{xfel_1} facilities are operational since 2009, with the first being in Stanford (US), and the European XFEL being operated in Hamburg since 2017.
The electron source and accelerator stage is followed by a magnetic undulator structure where the X-ray beam is produced. The electron beam is then trapped and dumped, while
the X-ray beam is used for time-resolved methods to study the structural and electronic dynamics of matter at the nanoscopic scale.
Recently planned XFELs have shorter pulse duration and higher brightness. For example, the SHINE facility in Shanghai that is planned to become operational in 2027 has a beam energy of 8 GeV, a repetition rate of 
$10^6$ and a pulse duration of 3-600 fs. Additional XFELs or major upgrades of existing ones are being proposed in Europe, with the possibility to inject additional usage cases at the conception stage, to be then 
combined into a facility for multiple applications. Their key characteristics are: high-energy, of about 8-10 GeV; 1 MHz repetition rate, but fanned out in various beam lines; 
atto-fempto second pulses; and Intense beam, of about 150 pC / bunch~\cite{xfel_2}.

\section{XFEL: a possibility for kaon physics}
\begin{figure}[htb]
    \centering
    \includegraphics[width=0.45\linewidth]{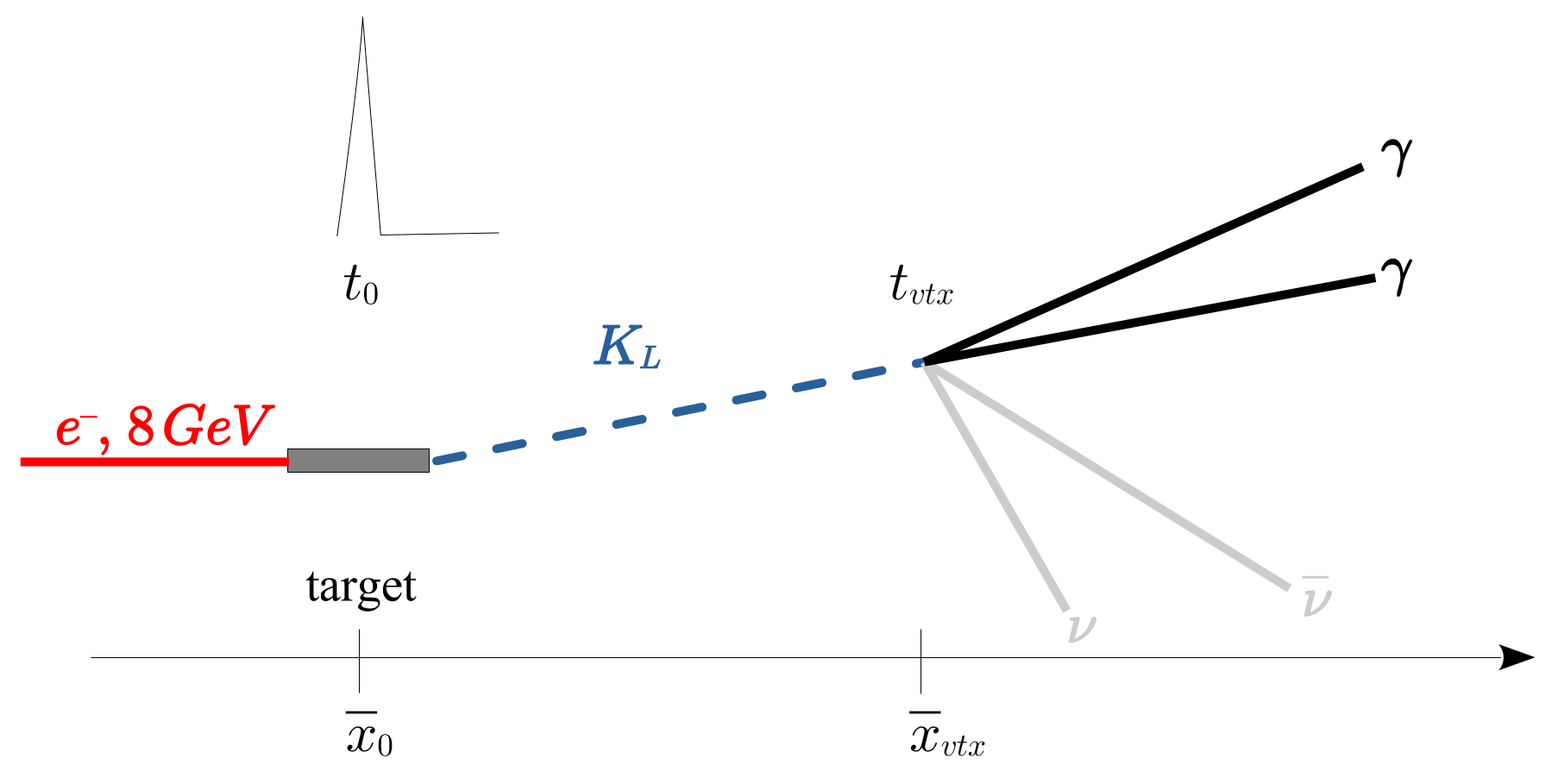}
    \includegraphics[width=0.45\linewidth]{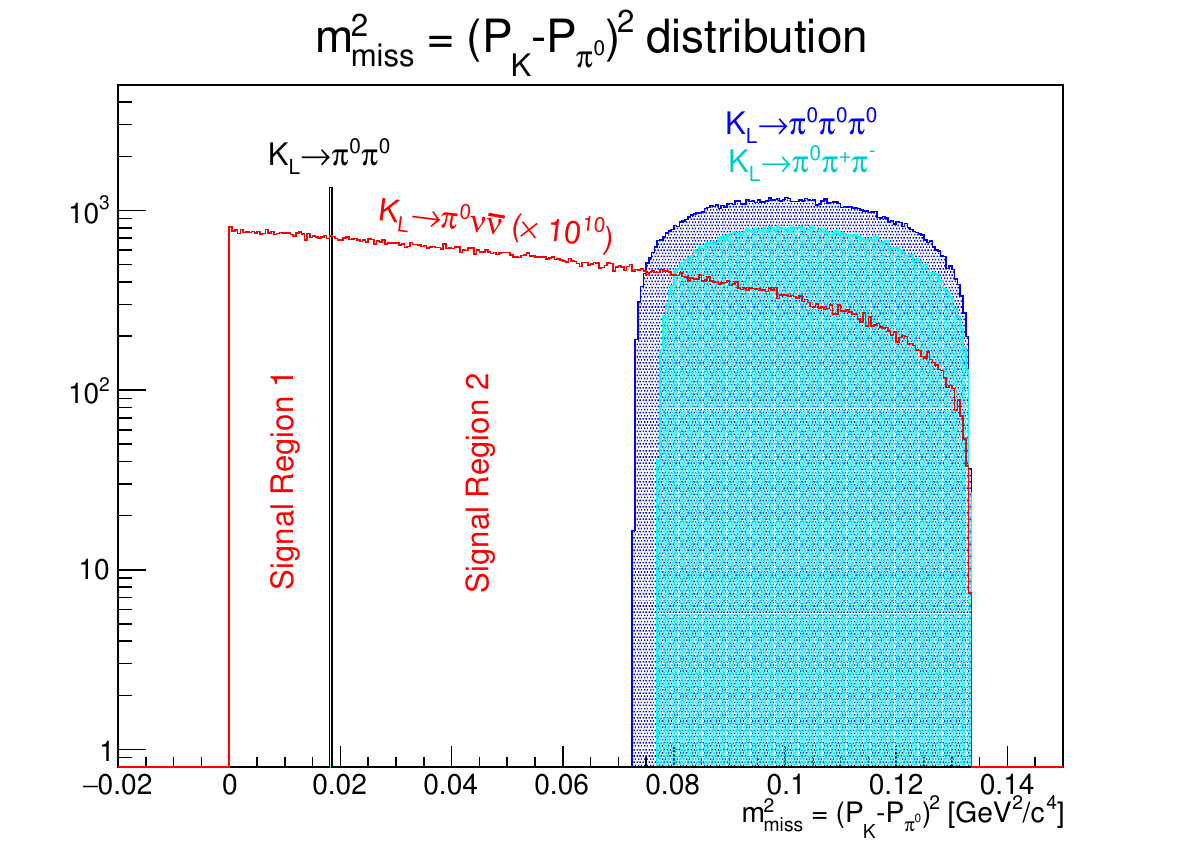}
    \caption{Left: Conceptual illustration of the time of flight method. Right:Missing mass distribution (arbitrary units vs $GeV^2 / c^2$). 
    Each component is scaled according to its branching ratio. The distribution of the $K_L \to \pi^0 \nu \overline{\nu}$ component is enhanced 
    by $10^{10}$ for better visibility. No particle veto is applied.}
    \label{fig:Figure1}
\end{figure}

A finely time-structured electron beam at a future XFEL facility could provide a unique opportunity for a next-generation kaon experiment, aiming for the first precise measurement 
of the $K_L \rightarrow \pi^0 \nu \bar{\nu}$ decay. In particular, it would offer an additional means of suppressing the dominant $K_L \rightarrow \pi^0 \pi^0$ and other backgrounds: 
the determination of the $K_L$ momentum $p_K$ via the time-of-flight (ToF) technique. 
A conceptual illustration of the ToF method is shown in Figure~\ref{fig:Figure1} (left).
The bunched electron beam from XFEL impinges on the production target at a well-defined time, with a temporal spread determined by the bunch length. Within that temporal spread, a $K_L$
may be produced in the target and subsequently decay within the fiducial volume at a position and time determined from the measured properties of the two photons from the $\pi^0$ decay.
Using the $K_L$ production and decay positions and times, its momentum can be determined, with a relative precision function of the spatial and temporal resolutions of the decay vertex, 
and decay length and time, the target thickness and the bunch length. If the electron bunch length is much smaller that the decay vertex time resolution, the momentum resolution 
is not limited by the electron beam specifications. 
Assuming realistic values for the relevant parameters (decay length = 10 m, decay time = 30 ns, decay vertex position resolution = 0.1 m, decay vertex time resolution = 500 ps, 
target thickness = 0.1 m, and electron bunch length = 1 ps), a relative momentum resolution of approximately 2\% can be achieved, serving as a representative benchmark for the 
performance of this technique.
The KOPIO experiment, proposed in the nineties but never realised, intended to use the conceptually same ToF technique, but with a dedicated and purposely built proton beam acceleration structure~\cite{kopio}.
The XFEL advantages here is that the kaon ``line'' can use the electron ``spent'' beam in parasitic mode, and the time structure is ``for free''; besides, the electron-beam environment is experimentally
cleaner than a proton-beam one.

With knowledge of the $K_L$ momentum on an event-by-event basis, stringent kinematic constraints can be applied to better discriminate genuine signal decays from background processes. 
A key variable that can be reconstructed is the squared missing mass, defined as:
$$m^2_{miss} =  (P_K - P_{\pi^0} )^2 =  m^2_K + m^2_{\pi^0} + \sqrt{m^2_K + |{\bf p}_K|^2 } \sqrt{m^2_{\pi^0}+ |{\bf p}_{\pi^0}|^2 } - {\bf p}_k \cdot {\bf p}_{\pi^0} $$
where $m_K$, $m_{\pi^0}$, $p_K$ and $p_{\pi^0}$, are the masses and respective measured momenta of $K_L$ and $\pi^0$.
Figure~\ref{fig:Figure1} (right) shows the theoretical distribution of $m^2_{miss}$ for the most common $K_L$ decay modes containing a $\pi^0$, compared with the distribution expected for the signal, with no detector 
resolution effects included in this illustration. Still, it is evident that two distinct signal regions can be defined, separated by the prominent $K_L \rightarrow \pi^0 \pi^0$ peak, 
as indicated in the figure. The precise boundaries of these regions are to be determined based on the final experimental specifications.
The study of $K_L$ decay kinematics through the $m^2_{miss}$ variable --- enabled by event-by-event reconstruction of the $K_L$ momentum using the ToF technique ---
has the potential to suppress the dominant $K_L \rightarrow \pi^0 \pi^0$ background, as well as the abundant $K_L \rightarrow \pi^0 \pi \pi$ modes, by about three orders of magnitude, 
in return relaxing the performance requirements on the photon veto system to a less challenging level.
Besides, ToF allows the residual backgrounds to be directly measured from data, by defining dedicated control regions where these modes dominate. 
Overall, this approach not only enhances background suppression but also allows for extra validation strategies to be applied.

\begin{figure}[htb]
    \centering
    \includegraphics[width=0.40\linewidth]{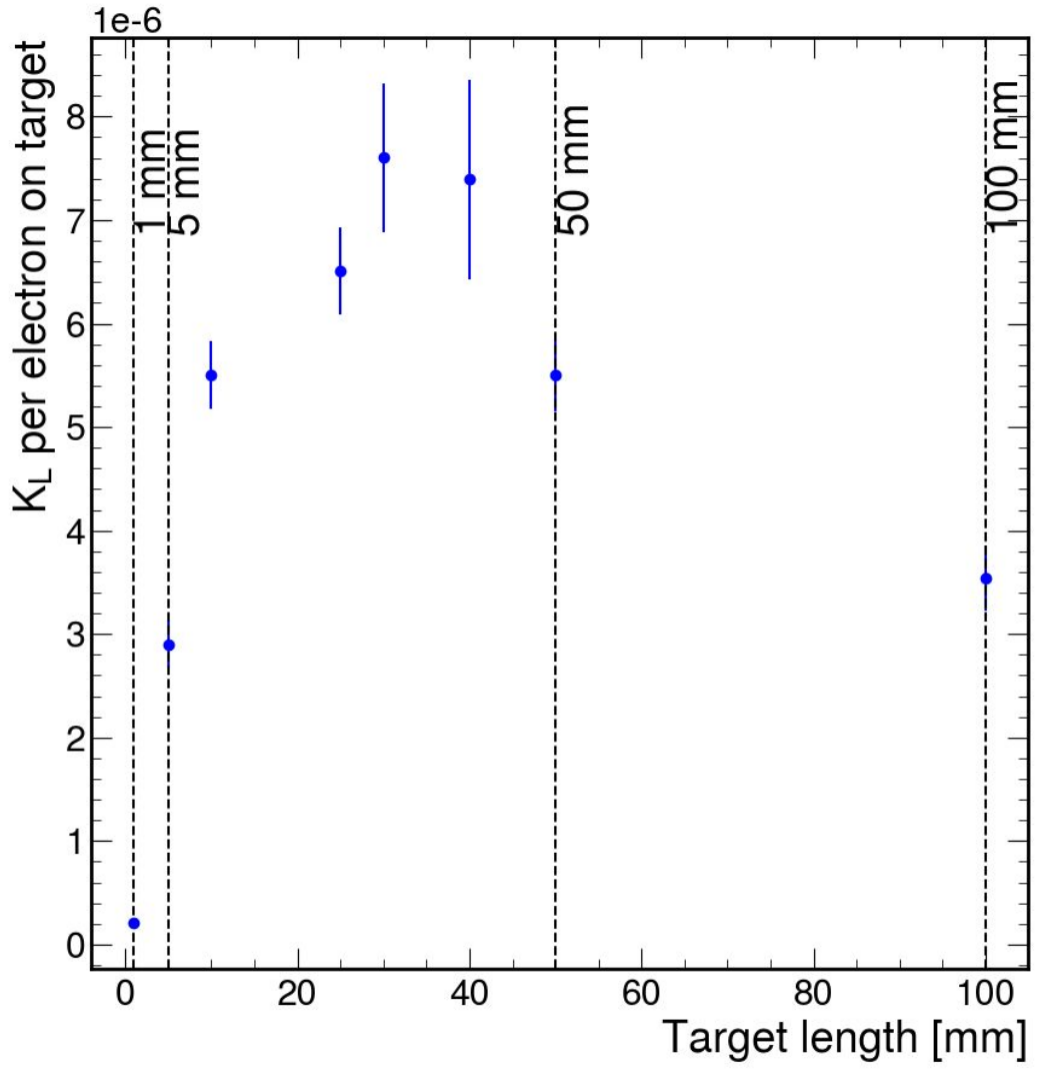}
    \includegraphics[width=0.40\linewidth]{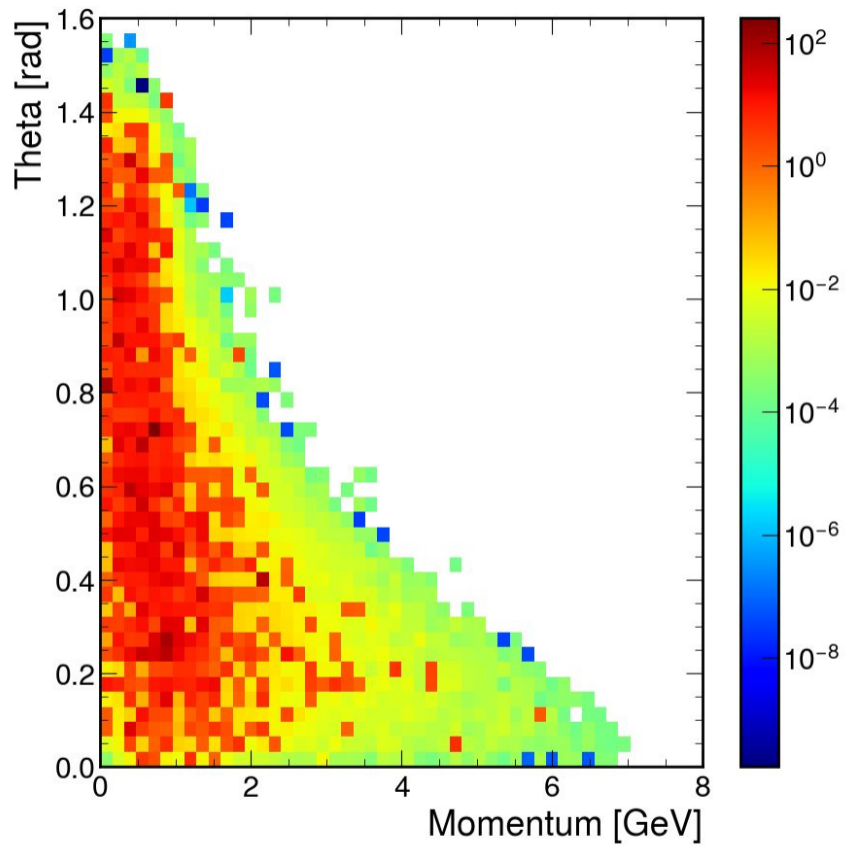}
    \caption{Left: number of $K_L$ per electron impinging on target versus target length in mm. Right: distribution of $K_L$ emission angle versus momentum for $K_L$ produced from target.}
    \label{fig:Figure2}
\end{figure}

To estimate the kaon yield per electron, an 8 GeV electron beam incident on a tungsten target was simulated using BDSIM~\cite{bdsim}, considering various target thicknesses. 
Figure~\ref{fig:Figure2} (left)  shows the resulting kaon yield per incident electron for each simulated thickness. 
The yield increases with target thickness up to a maximum of around $8\times 10^{-6}$ kaons per electron at about 30 mm, after which it begins to decline. 
Figure~\ref{fig:Figure2} (right) shows the distribution of the $K_L$ momentum versus emission angle, for a target of 30 mm. 
The angle spans almost evenly a range between 0 and 1.6 radians. Most of the momentum distribution lays between few MeV and 2.5 GeV, with a typical momentum 
of about 1 GeV and a tail reaching 7 GeV, for the forward angles.

\begin{figure}[htb]
    \centering
    \includegraphics[width=0.45\linewidth]{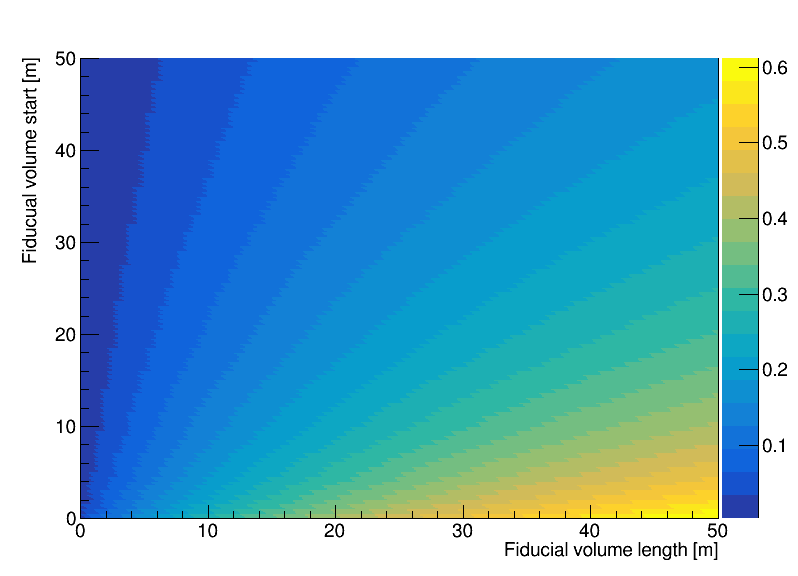}
    \includegraphics[width=0.45\linewidth]{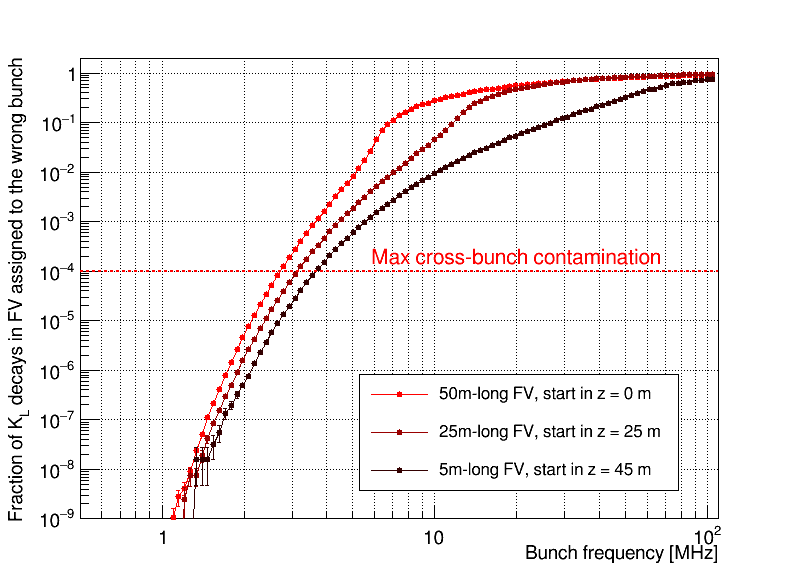}
    \caption{Left: Fraction of $K_L$ decays in fiducial volume, as a function of the start position (y axis) and length (x axis) of the fiducial volume. 
    Right: Fraction of $K_L$ decays in fiducial volume assigned to the wrong bunch, as a function of bunch frequency in MHz, for three different definitions of fiducial volume. 
    The maximum acceptable cross-bunch contamination is indicated by the red line.}
    \label{fig:Figure3}
\end{figure}

The fraction of $K_L$ mesons decaying within the fiducial volume depends on the $K_L$ momentum spectrum as well as the definition of the fiducial volume itself --- that is,
its length and its distance from the target. 
Figure~\ref{fig:Figure3} (left) illustrates the fraction of $K_L$ mesons decaying inside the fiducial volume for different combinations of starting position and length, 
both ranging from 0 to 50 m. 
Based on the $K_L$ momentum spectrum shown in Figure~\ref{fig:Figure2} (right), Figure~\ref{fig:Figure3} (left) shows that approximately 60\% of $K_L$ mesons decay 
within the first 50 meters from the target. 

The operating bunch frequency will be limited either by the maximum rate deliverable by the XFEL facility or by the highest frequency at which the ToF method can effectively be applied. 
For the ToF technique to work reliably, electron bunches must be spaced far enough apart to minimise the probability that a $K_L$ meson from a previous bunch enters the fiducial volume
during the detection window for the current bunch. If such overlap occurs, $K_L$ mesons from earlier bunches decaying in the fiducial volume during the current bunch's window
will be assigned the wrong production time, causing their time-of-flight to be systematically underestimated. 
This in turn leads to a systematic overestimation of the reconstructed momentum, degrading the accuracy of the kinematic reconstruction. 
To prevent this effect from limiting the ToF method's rejection power, the fraction of $K_L$ mesons from earlier bunches reaching the fiducial volume in the current bunch's
detection window must remain well below the target level required for kinematic background suppression, which is typically around $10^{-3} - 10^{-4}$. 
Besides the bunch frequency, several other factors play a role on this fraction: the $K_L$ momentum spectrum, the length of the fiducial volume, 
and its distance from the target. Figure~\ref{fig:Figure3} (right)  shows how the fraction of $K_L$ decays within the fiducial volume assigned to the wrong bunch varies 
with the bunch frequency, for different fiducial volume configurations.
Even with the least favourable fiducial volume definition, a bunch frequency exceeding 2.5 MHz is still usable while keeping the mis-reconstruction probability to less than $10^{-4}$, therefore 
the ToF technique can comfortably exploit the full potential of next-generation XFEL facilities where the target bunch frequency is 1 MHz.

The total number $N_{\pi^0\nu\nu}$ of reconstructed $K_L \to \pi^0 \nu \overline{\nu}$ decays in a given period $T$ can be estimated by the formula
\begin{equation}
N_{\pi^0\nu\nu} = N_{K}^{bunch} f_{bunch} \, T \, \mathcal{B}(K_L \to \pi^0 \nu \overline{\nu})\varepsilon_{reco},
\label{eq:Npi0nunu}
\end{equation}
where $N_K^{bunch}$ is the number of $K_L$ decays in the fiducial volume per bunch, $f_{bunch}$ is the operating bunch frequency, 
$\mathcal{B}(K_L \to \pi^0 \nu \overline{\nu})$ is the $K_L \to \pi^0 \nu \overline{\nu}$ branching ratio and $\varepsilon_{reco}$ is the reconstruction efficiency, 
which corresponds to the probability of reconstructing a $K_L \to \pi^0 \nu \overline{\nu}$ decay in the fiducial volume.
The number $N_K^{bunch}$ of $K_L$ decays in the fiducial volume per bunch depends on the number~$N_e$ of incoming electrons per bunch, the kaon yield per 
incident electron~$\rho_K^e$, the fraction $\varepsilon_{coll}$ of the $K_L$ selected by the collimation system, and the fraction $\varepsilon_{FV}$ of selected $K_L$ mesons 
that decay within the fiducial volume:
\begin{equation}
N_{K}^{bunch} = N_e \, \rho^{e}_{K} \, \varepsilon_{coll} \, \varepsilon_{FV}.
\label{eq:Nkbunch}
\end{equation}
The number $N_e$ depends on the operating beam current per bunch. 
A beam current of 150 pC per bunch corresponds to a number $N_e = 9\times 10^8$ electrons per bunch.

By combining all the factors and assuming 270 days of data-taking per year with a conservative bunch repetition rate of 100 kHz, a rough estimate of the total number 
of reconstructed signal decays over five years of data taking can be made:
\begin{equation}
N_{\pi^0\nu\nu} = 2.2 \times 10^5 \cdot \varepsilon_{coll} \cdot \frac{\varepsilon_{FV}}{0.3} \cdot \frac{\varepsilon_{reco}}{0.3}.
\label{eq:Npi0nunu}
\end{equation}

The value of $\epsilon_{coll}$ is highly dependent on the experimental strategy: it can range from approximately $10^{-6}$ for setups using tightly collimated beams, to values near 1 
for configurations covering the full solid angle. As a result, $\epsilon_{coll}$  cannot be reliably estimated without a more detailed definition of the experimental layout. 
Given that achieving approximately $O(100)$ reconstructed $K_L \to \pi^0 \nu \overline{\nu}$ decays would enable a precise measurement of its branching ratio, 
a value of $\epsilon_{coll} \ge 4 \times 10^{-4}$ must be targeted. For comparison, a value of the same order could be obtained using a similar collimation system to the one that was foreseen  
in the KOPIO experiment which had a solid angle of about 500 $\mu$rad~\cite{kopio}.

\section{Conclusions}
Flavour physics - and kaon physics, in particular - plays a prominent role in the quest for physics beyond the Standard Model.
A kaon experiment at an XFEL facility would enable the continuation of this successful research program in Europe following the conclusion of the NA62 experiment. 
The XFEL characteristics would allow a substantial step change in the measurement of $K_L \rightarrow \pi^0 \nu \bar{\nu}$, which is notoriously one the most interesting 
channels in flavour physics, and possibly the hardest to measure. The experiment presented here is more compact and relatively less expensive than typical kaon experiments, 
and it would exploit the XFEL's extreme bunching for ToF purposes in a parasitic manner, without interfering with the facility's primary users, using the electron "spent" beam.
The experiment would not be limited by the XFEL repetition rate or by the electron current per bunch. Further studies are needed to establish a plausible experimental layout 
and realistic detector specifications.

\end{document}